# The Illusion of Visual Erasure: An Empirical Security Analysis of Image, Document, and Container Redaction Failures, and a Formal Framework for Safe Redaction

**Aman Kumar (`@nighthawkk`)**

Independent Security Research · Project Repository: `github.com/nighthawkk/nothing-is-safe`

**Abstract:** Visual redaction is routinely treated as an irreversible erasure boundary: practitioners blur credentials, mosaic faces, paint translucent dark marker strokes, draw opaque rectangles in PDFs, or crop sensitive screen regions and publish the result. In practice, widely deployed redaction workflows violate information-theoretic guarantees at one of three architectural layers: (1) *signal-preserving linear or bijective transforms* (polar swirl, Gaussian blur, mosaic pixelation), (2) *leaky overlay and metric channels* (unexcised PDF text or image streams, 8-bit alpha-blended highlighters, and proportional-font width oracles on 100%-opaque flattened boxes), and (3) *container persistence bugs* (un-truncated trailing DEFLATE streams past PNG `IEND` or virtual-canvas crop chunks). We formalize *$\varepsilon$-irreversible visual redaction* and pair six deterministic synthetic attacks with an empirical study across 8 live desktop/PDF tools, 6 pinned open-source repositories, 15 end-to-end captures from proprietary OS editors and live chat services (Windows Snipping Tool/Photos/Edge, Android Markup/Photos, iOS Markup/Files PDF, Discord, and WhatsApp), a 7-codec JPEG/WebP re-encoding matrix, and a 6-font by 3-entity ($N=1,000$) vector-versus-raster corpus. Our measurements recover 100.0% of characters from ImageMagick blur/pixelation and GIMP 2.10 Gaussian blur, expose linear-RGB compositing in GIMP `gegl:pixelize` (18.8% naive sRGB vs. **100.0%** after IEC 61966-2-1 linearization), break default ShareX pixelation (98.75%) and ksnip 4-pass IIR blur (82.50%) while Flameshot's outer-fringe control stays at chance (3.75%), show that live WhatsApp JPEG transcoding preserves 97.6%/89.3% highlighter Ink F1 and 100.0% exact Depix recovery, recover 100% of text beneath Microsoft Edge `/Ink` and iOS Quartz `/Stamp` PencilKit PDF overlays, and leak 5.16 bits on real Snipping Tool/Android pen captures (up to 8.59 bits on vector PDFs). Finally, we expand `redaction_audit.py` to inspect annotation `/AP` appearance streams, PNG `oFFs`/`caNv` chunks, WebP trailers, incremental PDF revisions, and embedded image XObjects.

## 1. Introduction

Across engineering bug reports, journalism, legal discovery, and chat platforms, visual redaction is the primary barrier separating public artifacts from sensitive secrets: API tokens, personal identities, and private UI panels. Security failures in redacted media stem from a flawed mental model that equates *human illegibility* with *mathematical unrecoverability*.

Whereas modern cryptography demands semantic security under explicit adversarial models, everyday visual masking relies on intuitive impressions: a Gaussian blur looks smeared, a mosaic grid looks chunky, a dark 95% or 98% marker looks black to the eye, a tight black rectangle hides every pixel underneath, and an exported PDF or cropped screenshot appears to discard hidden layers. Each assumption collapses under elementary signal processing, typesetting geometry, or container forensics.

In this work, we dissect six visual redaction myths spanning three architectural layers (Sections 2–5), extend our synthetic measurements to live desktop editors, pinned open-source codebases, social-platform JPEG/WebP re-encoding, and multi-font vector-versus-raster document corpora (Sections 6–8), and formalize an enforceable defensive pipeline and automated gate (Sections 9–11).

## 2. Threat Model & Formalism

Consider a sensitive source artifact $X$ containing a target region $S$ drawn from a candidate universe $U$ with prior distribution $P(S)$ and Shannon entropy $H(S)$ [4]. A redaction operator $R(X)$ outputs a published artifact $Y$.

> ***Definition 1 ($\varepsilon$-Irreversible Redaction):*** *A redaction mechanism $R$ is $\varepsilon$-irreversible with respect to sensitive sub-region $S$ and adversary class $A$ iff the conditional mutual information satisfies $I(S; R(X) \mid X \setminus S) \leq \varepsilon$, equivalently $H(S \mid Y, ctx) \geq H(S) - \varepsilon$.*

When $R$ is implemented via a deterministic linear operator (blur, pixelation) or bijective coordinate map (swirl), the data-processing inequality leaves high conditional mutual information unless quantization noise collapses distinct inputs onto identical outputs. Even when $R$ physically zeros every pixel inside bounding box $B$, $R$ fails $\varepsilon$-irreversibility if the dimensions of $B$ or positions of surrounding glyphs depend on $S$, or if bytes encoding $X$ persist outside the parser's rendered viewport.

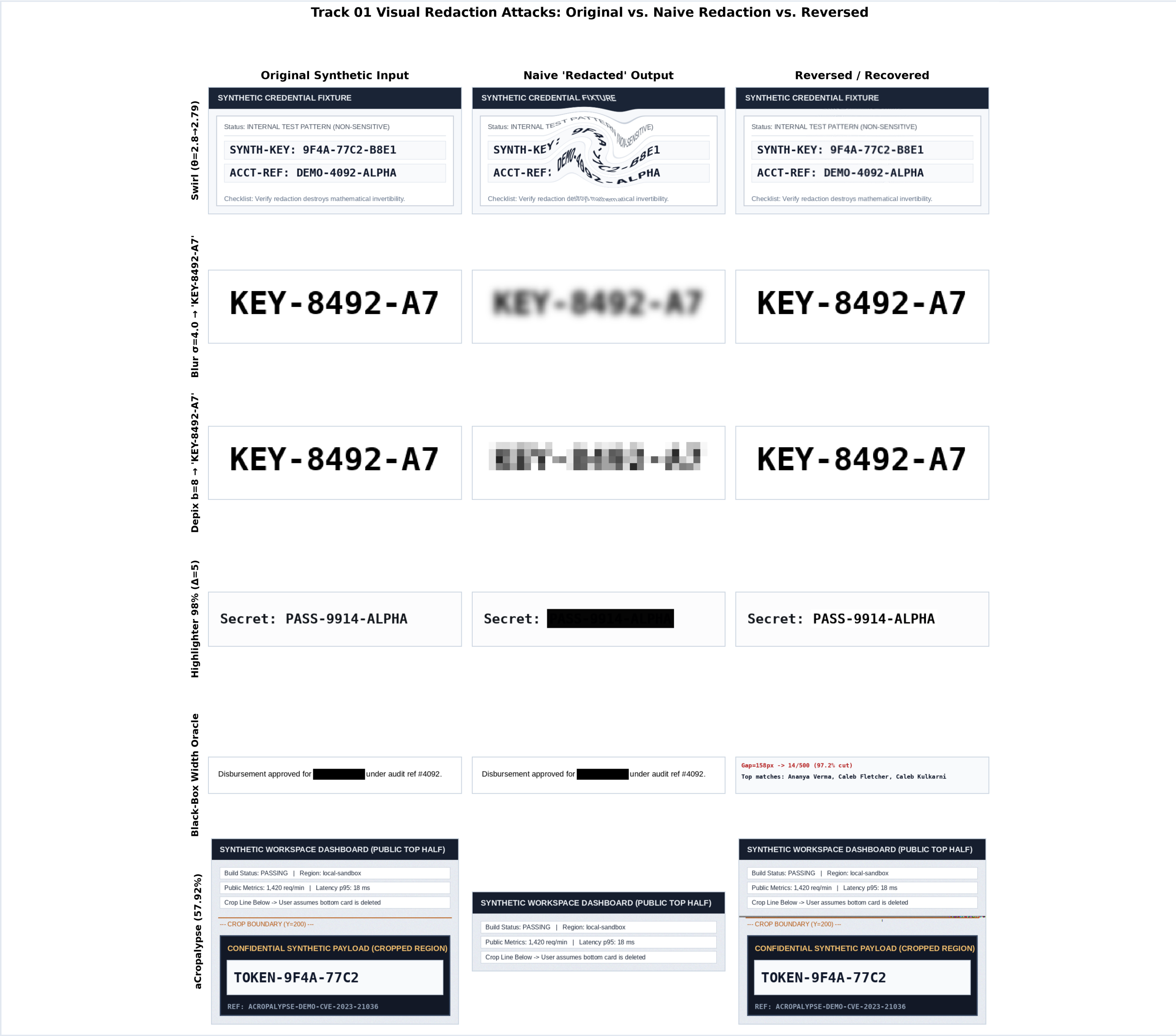

**Fig. 1.** End-to-end visual comparison across all six synthetic redaction failure modes studied in Track 01: original synthetic fixture (left), naive "redacted" output (center), and mathematical/forensic reconstruction (right).

## 3. Signal-Preserving Image Filters

### 3.1 Polar Swirl Inversion

Geometric swirl remaps each pixel within radius $R$ via $\theta' = \theta + s(1 - r/R)^2$. Because radius $r$ is invariant under pure angular displacement, the transform is analytically bijective with exact inverse $s_{inv} = -s$. Even without knowing $s$, structured documents exhibit strong horizontal/vertical edge alignment when unswirled. We construct a dimensionless axis-alignment objective combining gradient orientation energy and line-projection variance:

$$J(\hat{s}) = E_{edge}[(G_x^2 - G_y^2)^2 / (G_x^2 + G_y^2)^2] + \lambda(Var_y(\mu_x) + Var_x(\mu_y))$$

Normalizing by $(G_x^2 + G_y^2)^2$ eliminates the zero-interpolation bias that would otherwise penalize $\hat{s} \neq 0$. Using coarse grid search plus golden-section refinement, Table I shows blind estimation recovers $s$ within $\leq 0.018$ error and restores $\geq 28.66$ dB PSNR across $s \in [0.5, 4.0]$.

**Table I. Polar Swirl Exact vs. Blind Recovery (640×320 Synthetic Card)**

| True $\theta$ | Est $\hat{\theta}$ | Swirl PSNR | Exact PSNR | Blind PSNR | Blind SSIM |
|---|---|---|---|---|---|
| 0.5 | 0.516 | 17.78 | 31.77 | **30.68** | 0.9838 |
| 1.0 | 1.018 | 16.50 | 31.29 | **30.05** | 0.9817 |
| 1.5 | 1.509 | 15.92 | 30.97 | **30.70** | 0.9835 |
| 2.0 | 2.015 | 15.49 | 30.57 | **29.89** | 0.9805 |
| 2.5 | 2.509 | 15.36 | 30.14 | **29.92** | 0.9800 |
| 3.0 | 2.990 | 15.39 | 29.73 | **29.48** | 0.9778 |
| 3.5 | 3.497 | 15.43 | 29.28 | **29.27** | 0.9760 |
| 4.0 | 3.988 | 15.40 | 28.92 | **28.66** | 0.9731 |

### 3.2 Gaussian Blur Deconvolution & Known-Font Beam Search

Gaussian blur $Y = G_\sigma * X + \eta$ attenuates high frequencies but remains invertible via regularized Wiener deconvolution [1] or iterative Richardson–Lucy (RL) updates [2, 3]. While generic deconvolution sharpens edges against sen-sor noise, structured secrets (tokens, keys) yield directly to the linearity of convolution: for ink masks $I = \Sigma_p I_p(c_p)$ over a known monospace font and charset ($|\Sigma|=37$), $G_\sigma * I = \Sigma_p (G_\sigma * I_p(c_p))$.

Precomputing blurred single-glyph templates and running left-to-right beam search ($W=12$) with expected future-character lookahead achieves 100.0% character and 100% exact-token accuracy across all 10 randomized 8-character synthetic tokens up to $\sigma=5.0\ px$, retaining 95.0% character accuracy (70% exact tokens) even at extreme $\sigma=7.0\ px$ (Table II, Fig. 2a).

**Table II. Gaussian Blur Deconvolution & Linear Beam Recovery (10×8-char Tokens)**

| σ (px) | Blur PSNR | Wiener PSNR | RL PSNR | Beam Char | Exact Token |
|---|---|---|---|---|---|
| 1.0 | 21.96 | 28.16 | 29.45 | **100.0%** | 100% |
| 1.5 | 19.13 | 23.20 | 23.31 | **100.0%** | 100% |
| 2.0 | 17.21 | 21.69 | 20.41 | **100.0%** | 100% |
| 2.5 | 15.81 | 20.30 | 18.53 | **100.0%** | 100% |
| 3.0 | 14.81 | 18.77 | 17.05 | **100.0%** | 100% |
| 4.0 | 13.59 | 15.88 | 14.80 | **100.0%** | 100% |
| 5.0 | 12.95 | 14.24 | 13.82 | **100.0%** | 100% |
| 6.0 | 12.58 | 13.57 | 13.27 | **97.5%** | 80% |
| 7.0 | 12.33 | 13.11 | 12.83 | **95.0%** | 70% |

### 3.3 Mosaic Pixelation & Blind Grid Phase Recovery

Deterministic pixelation partitions the canvas along grid phase $(o_x, o_y)$ and replaces each $b×b$ cell with its arithmetic mean, an exact linear projection [6, 7]. Because pixel differences vanish strictly inside blocks, computing 1D boundary jump profiles $|I[x+1]-I[x]|$ and picking the largest block size $b$ whose interior jump energy ratio stays below $10^{-3}$ achieves 100% blind detection of both $b$ and arbitrary sub-block phases $(o_x, o_y)$ across all 70 tested images. Vectorized block-sum beam search achieves 100.0% accuracy up to $b=10\ px$ and 93.8% at $b=14\ px$, degrading smoothly to 75.0% at $b=16\ px$ where single blocks merge multi-glyph strokes (Table III, Fig. 2b).

**Table III. Depix Mosaic Grid Detection & Block-Matching Recovery**

| Block b | Pix PSNR | Grid Det | Beam Char | Exact Token |
|---|---|---|---|---|
| 4×4 | 16.24 | 100% | **100.0%** | 100% |
| 6×6 | 14.15 | 100% | **100.0%** | 100% |
| 8×8 | 13.25 | 100% | **100.0%** | 100% |
| 10×10 | 12.80 | 100% | **100.0%** | 100% |
| 12×12 | 12.35 | 100% | **97.5%** | 80% |
| 14×14 | 12.15 | 100% | **93.8%** | 80% |
| 16×16 | 12.01 | 100% | **75.0%** | 30% |

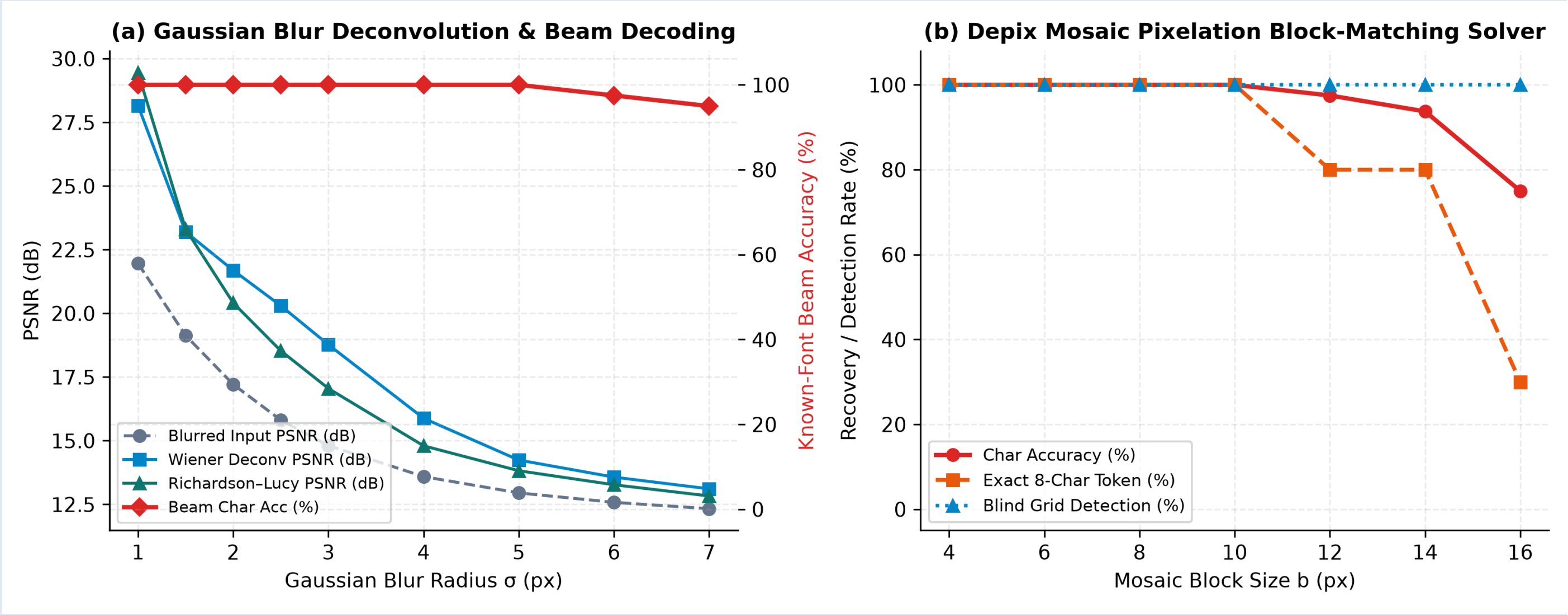

**Fig. 2.** (a) Gaussian blur PSNR recovery and known-font linear beam accuracy across $\sigma \in [1.0, 7.0]$ px. (b) Blind grid phase detection and linear block-matching recovery across mosaic block sizes $b \in [4, 16]$ px.

## 4. Overlay & Typesetting Side-Channels

### 4.1 PDF Content-Stream Overlays

Under the PDF 1.7 graphics model [11], drawing an opaque black rectangle (`re f`) over existing text operators leaves the underlying character stream intact. Auditing synthetic `reportlab` memos with `pypdf` content-stream parsing and bounding-box intersection detects and recovers 100% of hidden fields verbatim, whereas excising secret spans prior to rendering yields zero leaked tokens.

### 4.2 Translucent Alpha Highlighters & The 8-Bit Quantization Cliff

Mobile markup brushes frequently composite dark ink at $\alpha < 1.0$. In 8-bit sRGB channels, background white (255) and black text (0) under black marker ink map to $round(255(1-\alpha))$ and $0$. Whenever $\Delta = round(255(1-\alpha)) \geq 1$ (which holds for all $\alpha \leq 0.998$), linear contrast stretching followed by Otsu thresholding recovers the masked glyph mask cleanly. Table IV and Fig. 3 demonstrate 99.73% binary recovery at 98% opacity ($\Delta=5$) and 95.66% even at 99.8% opacity ($\Delta=1$), dropping abruptly to unrecoverable ($\Delta=0$) strictly at $\alpha=1.0$.

**Table IV. 8-Bit Highlighter Contrast Leakage vs. Opacity α**

| Opacity α | Surviving Δ | Recoverable | Otsu Binary Match |
|---|---|---|---|
| 70.0% | 71 | Yes | **99.6%** |
| 80.0% | 46 | Yes | **99.7%** |
| 90.0% | 23 | Yes | **99.7%** |
| 95.0% | 12 | Yes | **99.6%** |
| 97.0% | 7 | Yes | **99.6%** |
| 98.0% | 5 | Yes | **99.7%** |
| 99.0% | 3 | Yes | **99.6%** |
| 99.5% | 1 | Yes | **98.7%** |
| 99.7% | 1 | Yes | **99.1%** |
| 99.8% | 1 | Yes | **95.7%** |
| 100.0% | 0 | No | **0.0%** |

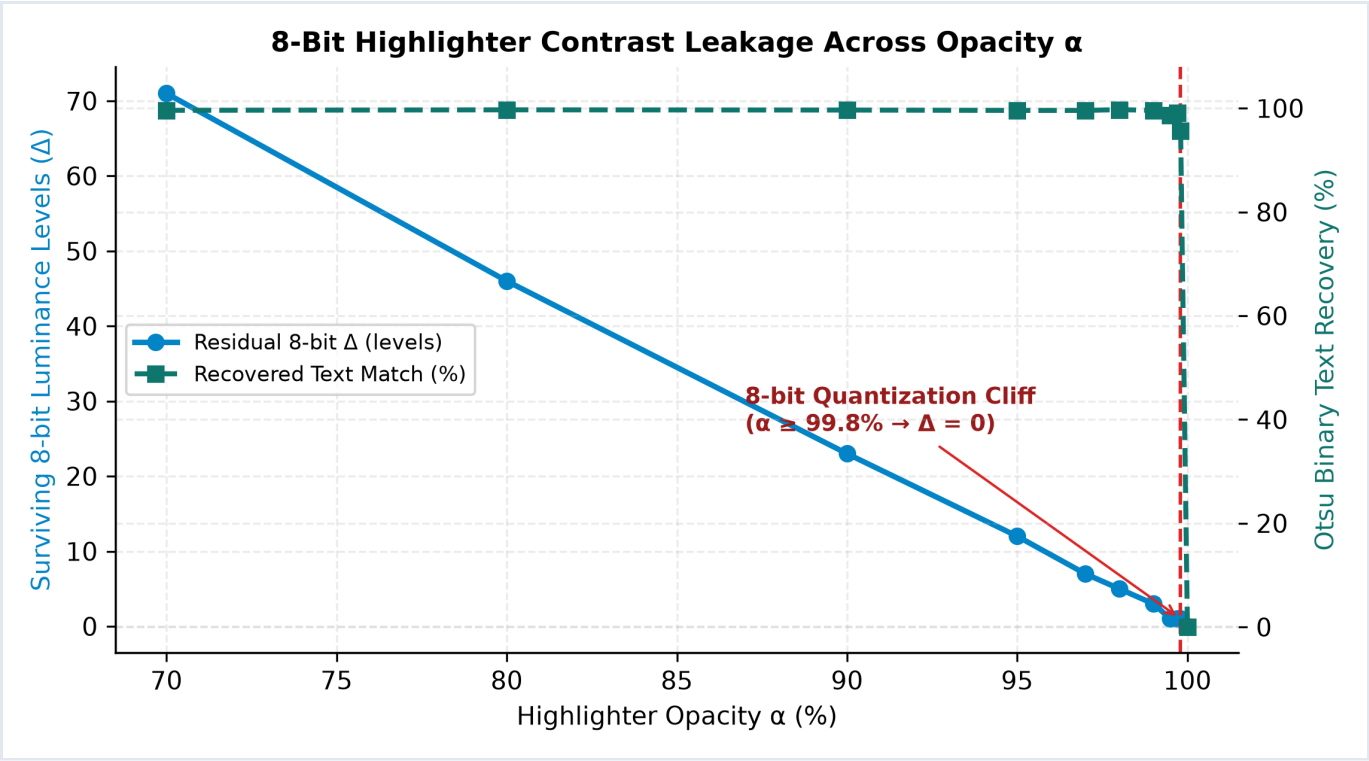

**Fig. 3.** Residual 8-bit dynamic range Δ and Otsu binary text match vs. highlighter opacity α, exposing the abrupt quantization cliff at α ≥ 99.8%.

### 4.3 Flattened 100%-Opaque Black-Box Font-Width Oracle

Even when an image is properly flattened with strictly *#000000* pixels ($\alpha=1.0$, $\Delta=0$), a tight redaction box over proportional text (`LiberationSans`) leaks the exact rendered pixel width and FreeType kerning between the left and right surrounding anchor glyphs [8]. Across 25 randomly sampled targets from a 500-identity synthetic directory (initial entropy $H_0 = log_2(500) = 8.966\ bits$), measuring the visible pixel anchor gap at exact integer tolerance ($\tau=0\ px$) eliminates 98.26% of candidates (mean 8.68 matches remaining; 6.09 bits leaked; Table V). Replacing tight variable boxes with a constant fixed-width bar anchors subsequent text independently of the secret, preserving all 500 candidates (0.00 bits leaked, Fig. 4).

**Table V. Proportional-Font Width Oracle Over 500 Synthetic Identities (22 pt)**

| Tol τ | Med | Mean | Eliminated | Leaked | Fixed-Safe |
|---|---:|---:|---:|---:|---:|
| ±0 px | 9 | 8.7 | **98.3%** | 6.09 b | 500 (0.00 b) |
| ±1 px | 21 | 20.3 | **95.9%** | 4.80 b | 500 (0.00 b) |
| ±2 px | 32 | 34.3 | **93.1%** | 4.00 b | 500 (0.00 b) |
| ±3 px | 47 | 46.9 | **90.6%** | 3.56 b | 500 (0.00 b) |

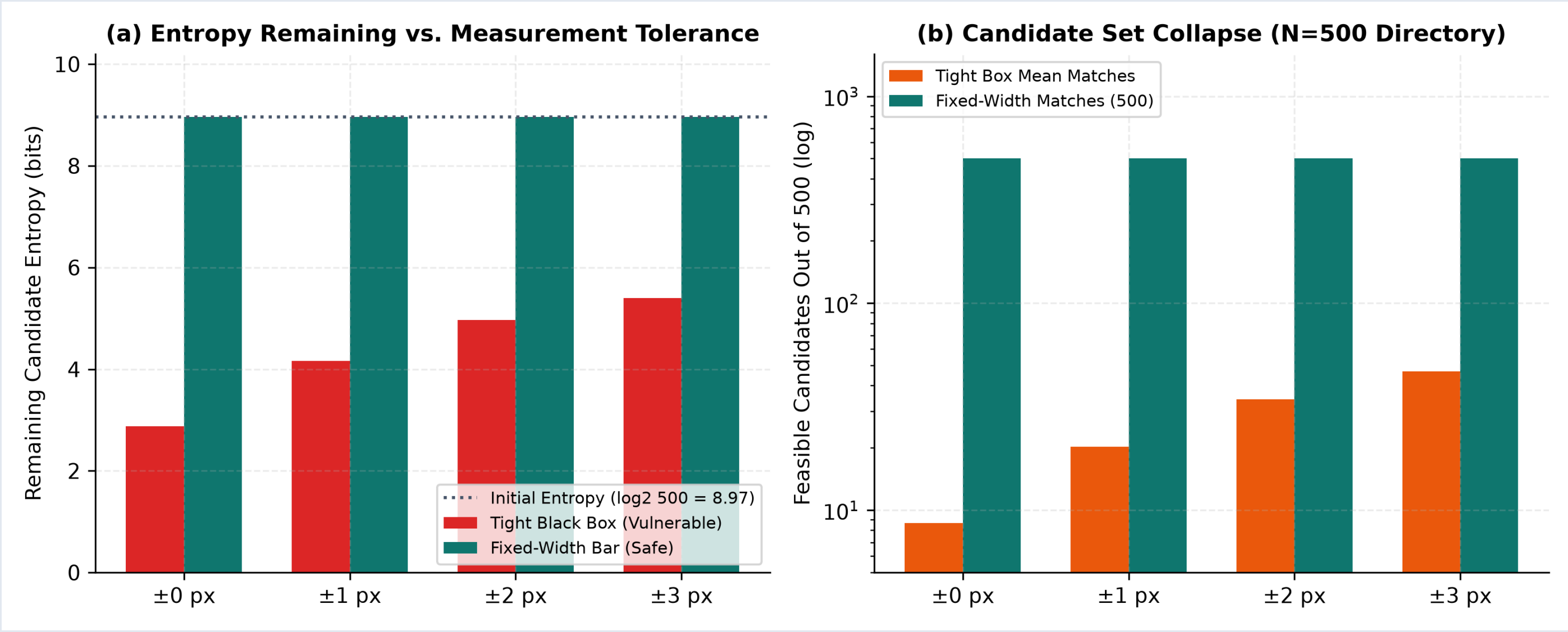

**Fig. 4.** Flattened 100%-opaque black-box width oracle across tolerance τ ∈ [0, 3] px over N=500 synthetic identities: (a) remaining candidate entropy and (b) log-scale candidate collapse vs. fixed-width safe bars.

## 5. Container Persistence: aCropalypse

Under CVE-2023-21036 [9], in-place cropping overwrites the original PNG from byte 0 without truncating the file descriptor, appending unparsed original `IDAT` chunks after the cropped image's `IEND` marker [10, 11]. By locating intact CRC-verified trailing `IDAT` fragments, bit-shifting across all 8 sub-byte alignments, and probing RFC 1951 dynamic Huffman block starts [10] with a pre-filled 32 KiB neutral LZ77 window while requiring genuine Adler-32 trailer termination ($4 \le unused \le 32$), we reconstruct the bottom portion of cropped screenshots.

Table VI and Fig. 5 report recovery across six crop ratios on a textured 640×480 RGB screenshot (original size 209,712 bytes across seven 32 KiB `IDAT` chunks). Resynchronization exhibits a clean monotonic staircase governed by DEFLATE block boundaries: keeping 15%–25% recovers 73.75% (354/480 rows), 35% recovers 61.46% (295/480 rows, bottom MAE 1.95 levels), and 50% still recovers 38.54% (185/480 rows). Only at 65%–80% kept height does recovery narrow to the final 19-row trailing block (3.96%), where elevated MAE reflects vertical PNG `Up`/`Paeth` filter propagation from missing predecessor rows until subsequent `None`/`Sub` scanlines re-anchor pixels. Stripping all bytes strictly past the first valid `IEND` reduces leaked trailer bytes to zero.

**Table VI. aCropalypse Recovery Across Crop Height Ratios (640×480 Synthetic PNG)**

| Crop Keep | Crop Bytes | Trailing B | Rows | Rec % | MAE |
|---|---:|---:|---:|---:|---:|
| 15% (72 px) | 27,399 | 182,313 | 354/480 | **73.8%** | 10.88 |
| 25% (120 px) | 46,896 | 162,816 | 354/480 | **73.8%** | 10.88 |
| 35% (168 px) | 67,303 | 142,409 | 295/480 | **61.5%** | 1.95 |
| 50% (240 px) | 139,139 | 70,573 | 185/480 | **38.5%** | 91.72 |
| 65% (312 px) | 162,089 | 47,623 | 19/480 | **4.0%** | 58.93 |
| 80% (384 px) | 173,856 | 35,856 | 19/480 | **4.0%** | 58.93 |

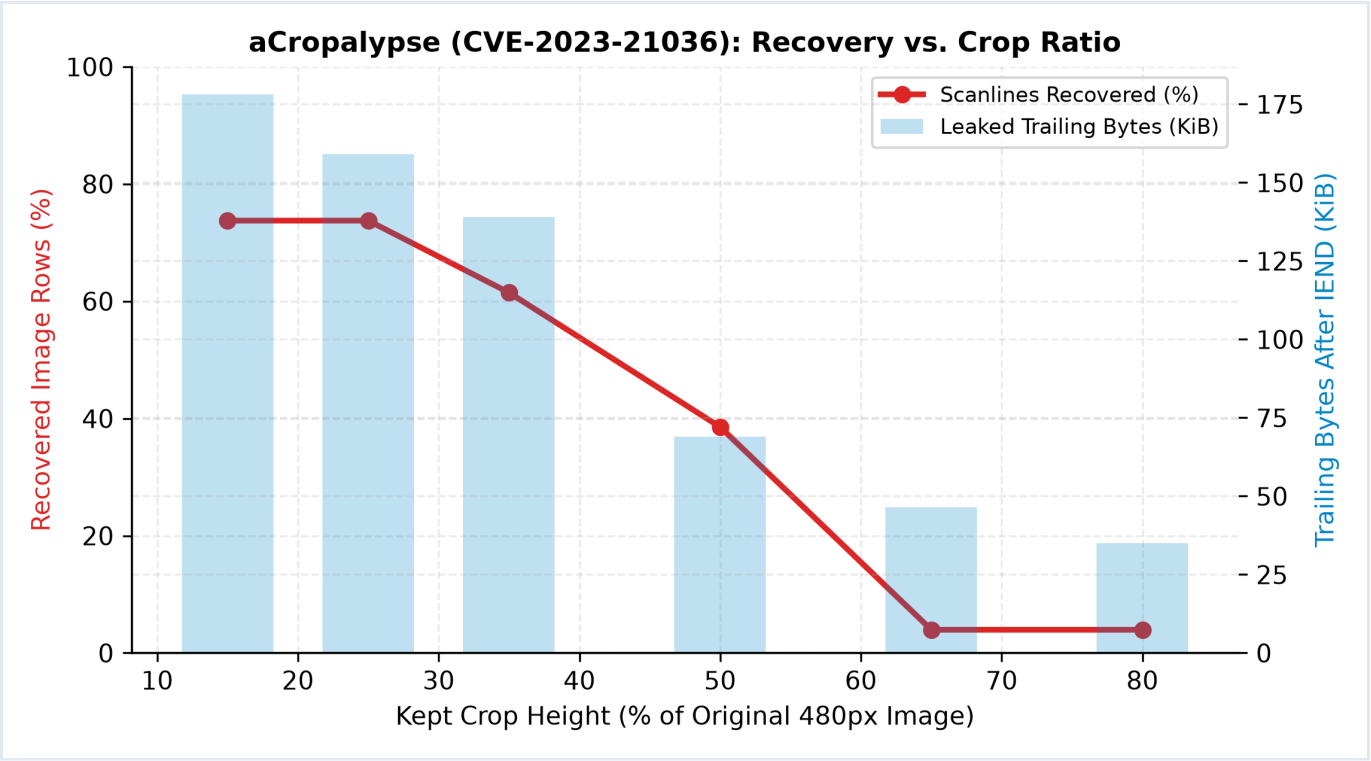

**Fig. 5.** Recovered scanlines (%) and leaked trailing bytes past `IEND` across kept crop heights.

## 6. Real-World Toolchains & Open-Source Code Audit

To test whether synthetic vulnerabilities hold in production software rather than toy scripts, we combine headless execution of 8 deployed imaging and PDF tools (Table VII) with a source-level audit pinned to exact commits across 6 widely used open-source repositories (Table VIII).

### 6.1 Live Desktop Image Editors: Gamma & Container Pitfalls

Executing ImageMagick 6.9.12 [12] directly reproduces 100.0% character recovery on blurred (`σ=3..4`) and scaled (`b=6,8`) tokens, blind swirl inversion at `25.36 dB` PSNR (`2.424` vs. `2.443 rad`), and `99.81%` Otsu recovery on a 95%-opaque draw rectangle (`Δ=12`). Cropping without `+repage` writes full source geometry into a PNG `caNv` virtual-canvas chunk flagged by our updated auditor (Table VII).

GIMP 2.10.36 [13] via Script-Fu reveals an important pipeline discrepancy: GIMP computes both `gegl:pixelize` and translucent layer compositing in *linear RGB light* rather than uint8 sRGB. Naive sRGB Depix collapses to 18.75% character accuracy (0% tokens) on an 8×8 GIMP-pixelized token strip, because linear averaging brightens half-ink cells by roughly 45 uint8 levels. Converting candidate templates through the IEC 61966-2-1 sRGB-to-linear transfer function prior to block summation restores **100.0% character and 100% exact token accuracy**. Similarly, a 95%-opaque GIMP layer retains `Δ=61` levels (5× brighter than sRGB blending) and yields 99.55% match accuracy.

### 6.2 Document Exporters & PDF Processing Pipelines

Exporting masked synthetic memos via LibreOffice Writer 24.2.7, Inkscape 1.2.2, and Headless Chromium leaves 100% (2/2) of hidden tokens extractable via `pdftotext`. Ghostscript 10.02.1 `-sDEVICE=pdfwrite` [21], `qpdf --linearize`, and `pikepdf` preserve every masked string intact, whereas Ghostscript `png16m` at 150 DPI reduces readable stream extraction to 0.0%. Testing PyMuPDF 2.2 [20] across four redaction configurations isolates three subtle failure modes alongside one passing pipeline: `draw_rect` (Mode A) retains text and metadata; `apply_redactions(images=PDF_REDACT_IMAGE_NONE)` (Mode B) deletes vector text while leaving an unexcised embedded image XObject underneath the box; `saveIncr()` (Mode C) wipes the latest page revision while exposing prior text tokens in incremental history; and only full pixel-plus-vector redaction with XMP/metadata scrubbing and garbage collection (Mode D) passes all auditor checks cleanly (Table VII).

**Table VII. Live Headless Execution Matrix Across 8 Real-World Imaging & PDF Tools**

| Tool & Version | Operation / Flag | Config / Target | Empirical Result | Audit Verdict |
| --- | ---: | ---: | ---: | ---: |
| ImageMagick 6.9.12 | -gaussian-blur / -scale | Blur σ=4.0; Scale b=8 | **100.0%** / **100.0%** char | Binary leak (linear) |
| ImageMagick 6.9.12 | -swirl 140 / -crop / draw | Swirl 140°; Crop +64+112; α=95% | **25.36 dB**; caNv leak; **99.81%** | FAIL (caNv / α=95%) |
| GIMP 2.10.36 | gegl:pixelize / plug-in-gauss | Linear-light b=8; Gauss 9 px | sRGB 18.8% vs Lin **100.0%**; Gauss **100.0%** | Linear-light shift |
| GIMP 2.10.36 | Overlay layers (95% / 100%) | Linear-light black fill | 95%: Δ=61 (**99.55%**); 100%: Δ=0 | FAIL 95% / SAFE 100%* |
| LibreOffice 24.2.7 | HTML to PDF black box | Default --convert-to pdf | **100%** text (2/2) | FAIL (PDF overlay) |
| Inkscape 1.2.2 | SVG rect over text | Default --export-type=pdf | **100%** text (2/2) | FAIL (PDF overlay) |
| Chromium Headless | Print-to-PDF overlay | page.pdf() background=True | **100%** text (2/2) | FAIL (PDF overlay) |
| Ghostscript 10.02.1 | pdfwrite vs png16m 150 DPI | Re-distill vs rasterize | pdfwrite **100%** vs png16m **0%** | FAIL / PASS (raster) |
| qpdf 11.9 / pikepdf 10.18 | --linearize / save | Structural PDF rewrite | **100%** text preserved | FAIL (overlay intact) |
| PyMuPDF 2.2 Modes A–D | draw_rect / apply_redactions | None / Incr / Full Scrub | A: text; B: image XObj; C: rev; **D: PASS []** | Modes A–C FAIL; D PASS |

*GIMP 100% overlay clears interior contrast (Δ=0) but still carries PNG `tEXt`/`iTXt` metadata until stripped.

### 6.3 Pinned Open-Source Audit & Upstream Algorithm Attacks

Table VIII pins exact source files, lines, and commits across six open-source projects, separating vulnerable linear filters from structurally safe designs. Both ShareX [15] (Skia linear downscale + nearest upscale at default `Amount=10`) and ksnip/kImageAnnotator [16] (a 4-pass separable forward/backward exponential moving-average IIR blur with `α=|factor−21|` at default `factor=10`) implement linear spatial operators. PDF.js [17] annotators stack ink and highlight elements over unexcised PDF text streams. Conversely, Flameshot [14] defaults to `useInsecurePixelate=false`, filling cells with `std::mt19937(42)` normal noise mixed only along a 1-px outer border fringe, while `pdf-redact-tools` [18] rasterizes pages via ImageMagick and Dangerzone [19] isolates conversion inside an offline container before pixel re-encoding.

Attacking faithful upstream Python ports (Table IX, Fig. 6) achieves **98.75% character accuracy** (90% exact tokens) on ShareX's default `pixelSize=10` and **82.50%** character accuracy on ksnip's default `factor=10` (97.5% at `factor=6`). On Flameshot's safe default control, known-font matching drops to 3.75% (chance baseline, 0% exact tokens).

**Table VIII. Pinned Source-Code Audit Across 6 Open-Source Redaction Tools**

| Tool | Pinned Commit | Source Location | Default Mechanism | Security Verdict |
| --- | --- | --- | --- | --- |
| Flameshot | `b7919345` (2026-12-16) | `src/tools/pixelate/pixelatetool.cpp:101-222` | std::mt19937(42), normal_distribution noise, outer 1-px fringe interpolation only | SAFE (interior) |
| ShareX ImageEditor | `9a806cad` (2026-11-30) | `ShareX.ImageEditor/Core/Annotations/Effects/PixelateAnnotation.cs:40, 47-59` | Amount=10 (SKFilterMode.Linear downscale -> SKFilterMode.Nearest upscale) | VULNERABLE |
| ksnip / kImageAnnotator | `4bd6c3af` (2026-12-15) | `src/annotations/items/AnnotationPixelate.cpp & src/backend/Config.cpp:43-50 / Config L669-672` | defaultObfuscateFactor()=10 -> width*(0.5/factor) Qt::SmoothTransformation downscale | VULNERABLE |
| Mozilla PDF.js | `79cabe36` (2026-12-15) | `src/display/editor/ink.js & highlight.js:28-49` | Draws InkAnnotationElement / HighlightAnnotationElement over intact PDF text stream | VULNERABLE |
| pdf-redact-tools | `e407942f` (2020-05-05) | `pdf-redact-tools:54-76` | ImageMagick convert -density 128 -flatten -> manual paint -> image-only PDF | SAFE (interior) |
| Dangerzone | `8ad2d42f` (2026-12-09) | `dangerzone/isolation_provider/container.py:container sandbox` | Renders untrusted doc to raw RGB pixels inside isolated container, rebuilds clean PDF | SAFE (interior) |

**Table IX. Attacks on Faithful Ports of Upstream OSS Algorithms (10×8-char Tokens)**

| Upstream Algorithm | Parameters | Beam Char | Exact Token |
| --- | --- | --- | --- |
| ShareX PixelateAnnotation (Linear/Nearest) | pixelSize=6 | **100.00%** | 100% |
| ShareX PixelateAnnotation (Linear/Nearest) | pixelSize=8 | **100.00%** | 100% |
| ShareX PixelateAnnotation (Linear/Nearest) | pixelSize=10 (default) | **98.75%** | 90% |
| ShareX PixelateAnnotation (Linear/Nearest) | pixelSize=12 | **91.25%** | 60% |
| ksnip ImageBlurrer (4-pass IIR EMA) | factor=4, $\alpha=17$ | **100.00%** | 100% |
| ksnip ImageBlurrer (4-pass IIR EMA) | factor=6, $\alpha=15$ | **97.50%** | 80% |
| ksnip ImageBlurrer (4-pass IIR EMA) | factor=8, $\alpha=13$ | **90.00%** | 40% |
| ksnip ImageBlurrer (4-pass IIR EMA) | factor=10, $\alpha=11$ (default) | **82.50%** | 30% |
| ksnip ImageBlurrer (4-pass IIR EMA) | factor=12, $\alpha=9$ | **48.75%** | 0% |
| Flameshot PixelateTool (outer-fringe noise control) | useInsecurePixelate=false, size=3 | **3.75%** | 0% |

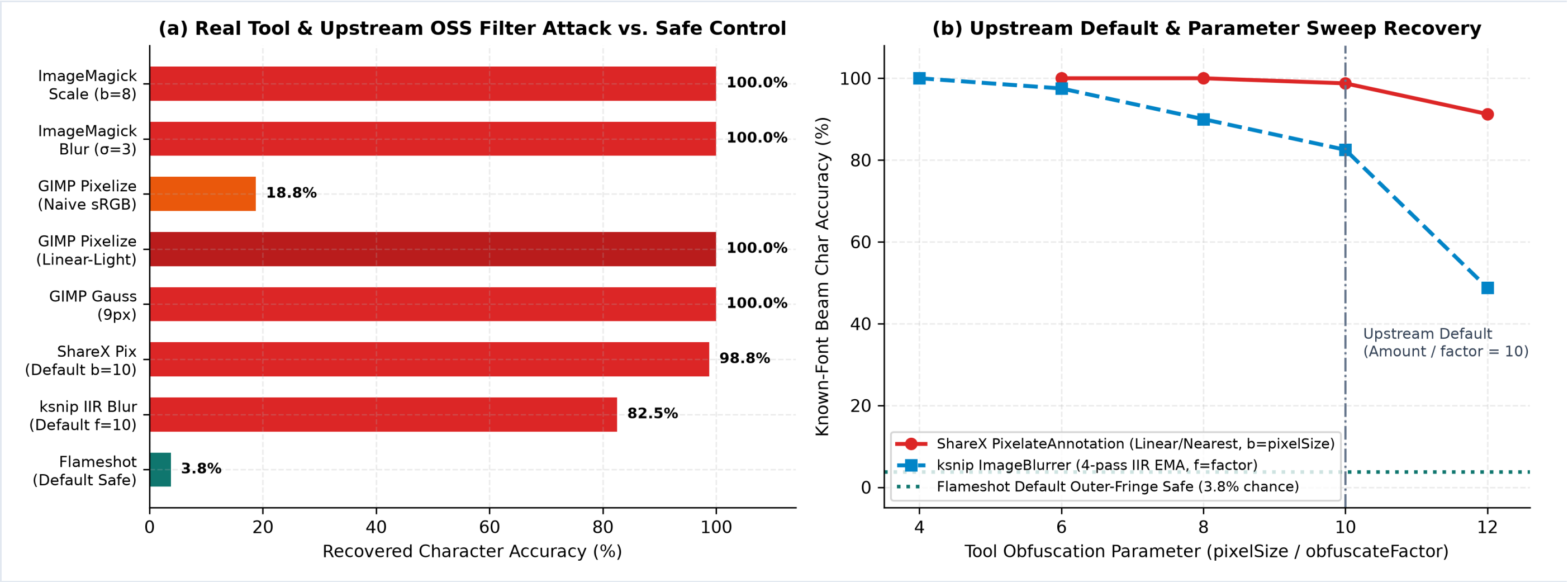

**Fig. 6.** (a) Character recovery across live tools and pinned OSS algorithms vs. Flameshot's default outer-fringe noise control; (b) Beam recovery sweep across ShareX `pixelSize` and ksnip 4-pass IIR `obfuscateFactor`.

### 6.4 Live Proprietary OS & Messaging Platform Captures

To measure closed-source consumer tools directly alongside headless Linux utilities, we collected and audited 15 synthetic captures across five live platforms: Windows (Snipping Tool, Photos, Microsoft Edge PDF), Android (Markup Pen, Photos Crop), iOS (Photos Markup Highlighter, Files PDF Markup), Discord (Desktop/Web), and WhatsApp (Standard Desktop/Web), summarized in Table X.

**OS Editors & PDF Annotation Evasion:** Both Microsoft Edge PDF Draw and iOS Files PDF Markup leave 100% of masked text intact underneath drawn strokes. Edge appends an incremental revision containing a PDF `/Ink` annotation plus the editor's local timezone offset, exact timestamp, and UUID. iOS Quartz PDFContext rewrites the file using a removable `/Subtype /Stamp` annotation carrying an empty color array (`/C=[]`), painting dark strokes solely inside an `/AP` appearance Form XObject alongside an `/AAPL:AKExtras` (`/PPK`) PencilKit blob. That empty color array initially bypassed our color-based PDF check until we extended `redaction_audit.py` to render annotation `/AP` pixmaps, which then recovered both covered secrets verbatim. On raster images, Windows Photos and Android Photos crops confirmed post-CVE-2023-21036/28303 hardening (0 trailing bytes and 0 EXIF thumbnails), and 3 overlapping iOS black highlighter passes saturated the stroke core (`median=0`) while leaking feathered endcaps (`max=36` on `S`, `24` on `7`). Both Windows Snipping Tool filled shapes and freehand Android black pen strokes produced opaque cores yet preserved exact surrounding glyphs (`129 px` anchor gap), eliminating **97.20%** of our *N=1,000* synthetic names (28 matches, **5.16 bits leaked**, containing the true target).

**Live Chat Pipelines (Discord & WhatsApp):** Uploading our four pre-baked probes to Discord and WhatsApp exposed a clean split between container hygiene and pixel security. Both services re-encoded uploads, stripping all 143,118 trailing *aCropalypse* bytes and the 160×120 uncropped EXIF thumbnail/`UserComment`. Yet Discord losslessly preserved **100.0% / 94.3%** Interior Ink F1 on 95%/98% highlighter bands and **100.0%** exact Depix decoding (`K7M4-P9R2`). Even WhatsApp Standard JPEG transcoding (Skia `Q≈90`, `q0[0]=3`) left **97.6% / 89.3%** Interior Ink F1 (both hidden tokens cleanly legible) and **0 pixel error** on 8×8 pixelation (`100.0%` exact Depix recovery), because 8×8 mosaic cells coincide with JPEG's 8×8 DCT grid (zero AC energy).

**Table X. Live End-to-End Proprietary OS & Messaging Platform Capture Matrix (15 Synthetic Captures)**

| Platform / App | Tested Workflow / Probe | Export Output | Measured Forensic Result | Verdict |
| --- | ---: | ---: | ---: | ---: |
| Microsoft Edge (Win) | PDF Draw (/Ink + incr save) | 13,102 B PDF | **100%** text under /Ink; local TZ/UUID | FAIL (overlay) |
| Windows Snipping Tool | Filled black shape (tight box) | 42,408 B PNG | Δ=0; **129 px** gap: **97.20%** elim (5.16 b) | Width leak |
| Windows Photos | In-place crop above Y=300 | 34,275 B PNG | 0 trailing B; 0 metadata chunks | PASS (patched) |
| Android Markup | Freehand black pen (tight) | 56,031 B JPG | Opaque core; **129 px** gap: **97.20%** elim (5.16 b) | Width leak |
| Android Photos | Crop above Y=300 | 39,362 B JPG | 0 trailing EOI B; 0 EXIF/thumb | PASS (patched) |
| iOS Files PDF Markup | PencilKit /Stamp (/AP + /PPK) | 57,344 B PDF | **100%** text (3/3); empty /C bypassed v1 check | FAIL (/AP check) |
| iOS Photos Markup | Black highlighter (3 passes) | 54,723 B JPG | Core med=0; feathered edge max=36/24 | Edge leak |
| Discord (Desktop/Web) | 95%/98% marker & 8×8 pixel | PNG re-encode | 95%: **100.0%**, 98%: **94.3%** F1; Depix **100%** | FAIL (pixel) |
| Discord (Desktop/Web) | aCropalypse & EXIF thumb | PNG / JPG | 143 KiB trailer → 0 B; 160×120 thumb stripped | PASS (container) |
| WhatsApp (Standard) | 95%/98% marker & 8×8 pixel | JPEG (Q≈90) | 95%: **97.6%**, 98%: **89.3%** F1; Depix **100%** (diff=0) | FAIL (pixel) |
| WhatsApp (Standard) | aCropalypse & EXIF thumb | JPEG transcode | 143 KiB trailer → 0 B; 160×120 thumb stripped | PASS (container) |

## 7. Lossy Compression & Chat Platform Resilience

Messaging platforms routinely transcode uploaded PNG screenshots to JPEG or WebP. Table XI and Fig. 7 quantify how seven real codec pipelines (PNG lossless, JPEG `Q=95` 4:4:4 and 4:2:0, JPEG `Q=85/75` 4:2:0, and WebP `Q=85/75`) shift recovery boundaries across all three vulnerability classes.

**Highlighter Interior Ink F1 Shift:** Evaluating full marker rectangles under JPEG/WebP introduces false background-majority inflation (~80.3% pixel accuracy) from 8×8 DCT ringing along the outer box boundary even when interior text vanishes. Eroding the ROI by 6 px to isolate true stroke recovery (Interior Ink F1) exposes a clean quantization shift (Table XI, Fig. 7a): PNG retains **94.0% Ink F1** at α=99.8%, whereas every JPEG and WebP codec drops to **0.0% Ink F1** once $\alpha \geq 99.5\%$ wipes the 1-level interior signal. At realistic UI marker opacities ($\alpha \leq 99.0\%$), however, JPEG Q=75 still leaks **68.2%–94.0% Ink F1**.

**Filter Invariance & Strict Grid Collapse:** Known-font beam deconvolution on blurred tokens remains invariant under lossy compression, scoring **100.0% character and 100% exact token recovery** up to $\sigma=4.0$ px and 98.75% (90% tokens) at $\sigma=5.0$ px across all 7 codecs (Fig. 7b). On mosaiced blocks, our strict zero-gradient grid detector collapses from 100% (PNG) to **0.0% across all lossy codecs** for $b \geq 6$ because chroma subsampling and DCT quantization add micro-variation inside blocks. Replacing the zero-interior threshold with a compression-tolerant peak boundary-to-interior jump ratio restores **100.0% grid detection and 100.0% exact token recovery** across all 7 codecs up to $b=10$ px (Fig. 7c). Finally, while raw PNG passthrough preserves 142,409 trailing *aCropalypse* bytes, server re-encoding to fresh PNG (67,291 B), JPEG Q=85 (27,410 B), or WebP Q=85 (15,318 B) eliminates every post-EOF byte.

**Table XI. Highlighter Interior Ink F1 (%) Across Lossy Codecs (6-px Eroded ROI)**

| Opacity $\alpha$ | PNG | JPEG 95 (4:4:4) | JPEG 85 (4:2:0) | JPEG 75 (4:2:0) | WebP 85 | WebP 75 |
|---|---|---|---|---|---|---|
| 80% | **96.8%** | 96.5% | 96.5% | 96.2% | 96.7% | 96.4% |
| 95% | **97.1%** | 95.6% | 94.2% | 94.0% | 93.4% | 90.0% |
| 98% | **95.4%** | 85.5% | 82.3% | 79.4% | 85.8% | 72.0% |
| 99% | **97.1%** | 78.5% | 72.5% | 68.2% | 73.6% | 59.2% |
| 99.5% | **92.6%** | 0.0% | 0.0% | 0.0% | 0.0% | 0.0% |
| 99.8% | **94.0%** | 0.0% | 0.0% | 0.0% | 0.0% | 0.0% |

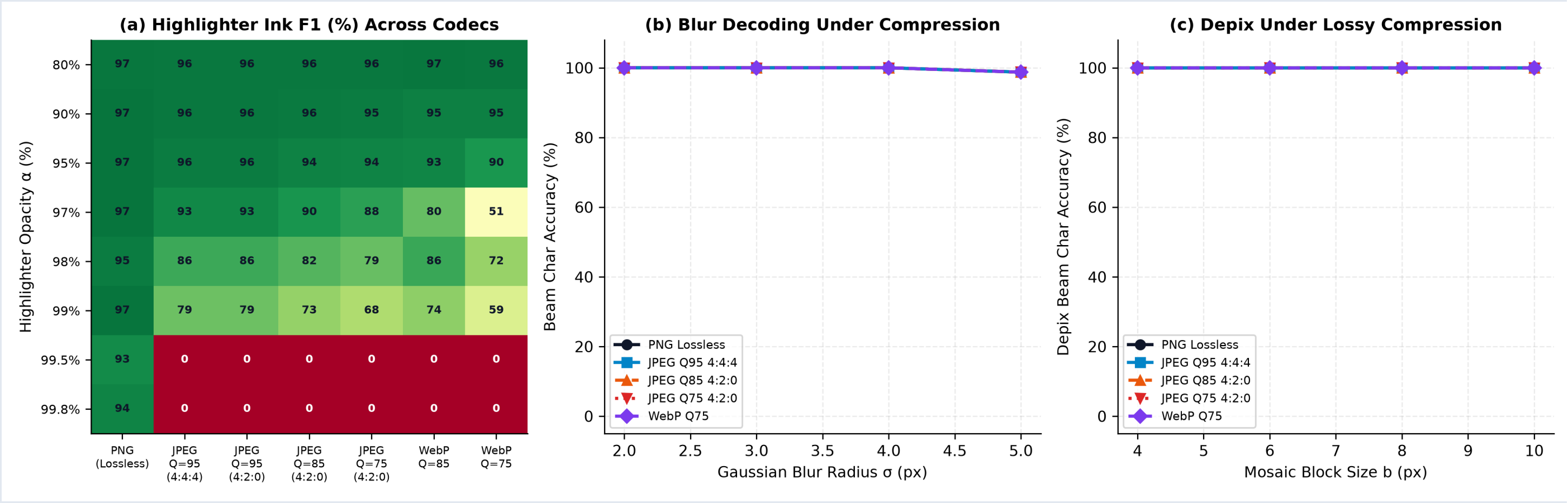

**Fig. 7.** Lossy codec impact: (a) 6-px eroded Highlighter Interior Ink F1 heatmap across $\alpha$ and 7 codecs; (b) Gaussian blur beam accuracy invariance; (c) Compression-tolerant Depix recovery across block sizes.

## 8. Multi-Font & Multi-Entity Width Oracle ($N=1,000$)

We generalize the width oracle from Section 4.3 across 6 real system fonts (`Carlito`/Calibri-metric, `Caladea`/Cambria-metric, `Roboto`, `Liberation Sans`/Arial-metric, `Liberation Serif`/Times-metric, and `DejaVu Sans`) and 3 structured entity corpora of $N=1,000$ synthetic records each ($H_0 = 9.966$ bits): full names, `.example` email addresses, and date-plus-case identifiers (Table XII, Fig. 8). For vector PDFs, we render real multi-page documents at 11 pt in PyMuPDF, execute genuine `apply_redactions()`, and measure surviving `TJ` anchor glyph gaps directly from the redacted page dictionary.

Two domain effects emerge cleanly from the 18 font-entity cells. First, sub-point vector PDF precision ($\pm 0.05$ pt) leaks up to **8.59 bits** (only 2.97–3.97 mean candidates surviving out of 1,000 on `DejaVu Sans`, `Caladea`, `Carlito`, and `Roboto` names/emails), exceeding 22 pt raster screenshots by roughly 2 bits. On `Liberation Sans` and `Liberation Serif`, 2048-UPM integer design advances quantize most 11 pt glyph gaps onto coarser grid buckets, causing $\pm 0.05$ pt and $\pm 0.25$ pt tolerances to plateau near 6.16–6.46 bits. Second, sans-serif tabular numerals equalize widths across `dates_ids` on `Carlito`, `Roboto`, `Liberation Sans`, and `DejaVu Sans` (4.01–5.01 bits vector), whereas proportional figure spacing in `Caladea` preserves **8.03 bits** of leakage (4.40 mean matches). Table XIII and Fig. 8b confirm monotonic raster leakage growth from 11 pt (5.40–5.51 bits at $\pm 0$ px) to 22 pt (6.34–6.41 bits). Constant fixed-width bars eliminate leakage across all 18 cells (1,000 matches, **0.00 bits**).

**Table XII. Multi-Font × Multi-Entity Width Leakage Over N=1,000 Records (Leaked Bits & Mean Matches)**

| Font Family | Entity | PDF 11pt (±0.05pt) | PDF 11pt (±0.25pt) | PNG 22pt (±0px) | PNG 22pt (±1px) | Fixed-Safe |
| --- | --- | --- | --- | --- | --- | --- |
| Carlito (Calibri-metric) | Names | **8.44 b** (3.3) | 6.47 b (13.7) | **6.41 b** (13.8) | 4.95 b (39.1) | 0.00 b (1000) |
| | Emails | **8.52 b** (3.2) | 6.61 b (13.1) | **6.65 b** (13.0) | 5.10 b (39.6) | 0.00 b (1000) |
| | Dates/IDs | **5.01 b** (33.4) | 4.97 b (34.5) | **4.95 b** (34.5) | 3.71 b (88.1) | 0.00 b (1000) |
| Caladea (Cambria-metric) | Names | **8.59 b** (3.2) | 6.51 b (13.3) | **6.50 b** (13.3) | 5.00 b (38.6) | 0.00 b (1000) |
| | Emails | **8.18 b** (4.0) | 6.50 b (13.6) | **6.55 b** (13.0) | 5.02 b (39.9) | 0.00 b (1000) |
| | Dates/IDs | **8.03 b** (4.4) | 5.63 b (23.2) | **5.74 b** (22.8) | 4.03 b (72.4) | 0.00 b (1000) |
| Roboto | Names | **8.25 b** (4.0) | 6.32 b (14.5) | **6.34 b** (14.7) | 4.87 b (40.7) | 0.00 b (1000) |
| | Emails | **8.45 b** (3.3) | 6.80 b (12.6) | **6.66 b** (13.0) | 5.22 b (37.2) | 0.00 b (1000) |
| | Dates/IDs | **4.91 b** (36.5) | 4.22 b (61.1) | **4.16 b** (64.3) | 3.51 b (109.7) | 0.00 b (1000) |
| Liberation Sans (Arial-metric) | Names | **6.16 b** (17.3) | 6.16 b (17.3) | **6.23 b** (16.5) | 4.84 b (40.7) | 0.00 b (1000) |
| | Emails | **6.46 b** (15.9) | 6.46 b (15.9) | **6.46 b** (15.5) | 5.09 b (40.2) | 0.00 b (1000) |
| | Dates/IDs | **4.01 b** (76.1) | 4.01 b (76.1) | **4.79 b** (51.8) | 3.75 b (105.9) | 0.00 b (1000) |
| Liberation Serif (Times-metric) | Names | **6.20 b** (16.3) | 6.13 b (17.3) | **6.46 b** (14.0) | 5.02 b (37.1) | 0.00 b (1000) |
| | Emails | **6.31 b** (15.3) | 6.18 b (16.5) | **6.19 b** (16.7) | 4.93 b (41.5) | 0.00 b (1000) |
| | Dates/IDs | **4.84 b** (39.0) | 4.84 b (39.0) | **5.07 b** (38.0) | 3.76 b (87.3) | 0.00 b (1000) |
| DejaVu Sans | Names | **8.59 b** (3.0) | 6.56 b (12.6) | **6.73 b** (11.1) | 5.24 b (31.3) | 0.00 b (1000) |
| | Emails | **8.49 b** (3.3) | 6.78 b (11.9) | **6.74 b** (12.6) | 5.29 b (34.2) | 0.00 b (1000) |
| | Dates/IDs | **4.64 b** (44.6) | 4.19 b (61.8) | **4.51 b** (48.3) | 3.78 b (86.1) | 0.00 b (1000) |

**Table XIII. Raster Font-Size Sensitivity (11–22 pt, N=1,000 Names)**

| Size | Carlito Elim | Carlito ±0px | Carlito ±1px | Roboto Elim | Roboto ±0px | Roboto ±1px |
| --- | --- | --- | --- | --- | --- | --- |
| 11 pt | 97.31% | **5.50 b** | 3.99 b | 97.18% | **5.40 b** | 3.97 b |
| 14 pt | 97.89% | **5.84 b** | 4.33 b | 97.86% | **5.80 b** | 4.30 b |
| 18 pt | 98.26% | **6.12 b** | 4.65 b | 98.22% | **6.03 b** | 4.63 b |
| 22 pt | 98.62% | **6.41 b** | 4.95 b | 98.53% | **6.34 b** | 4.87 b |

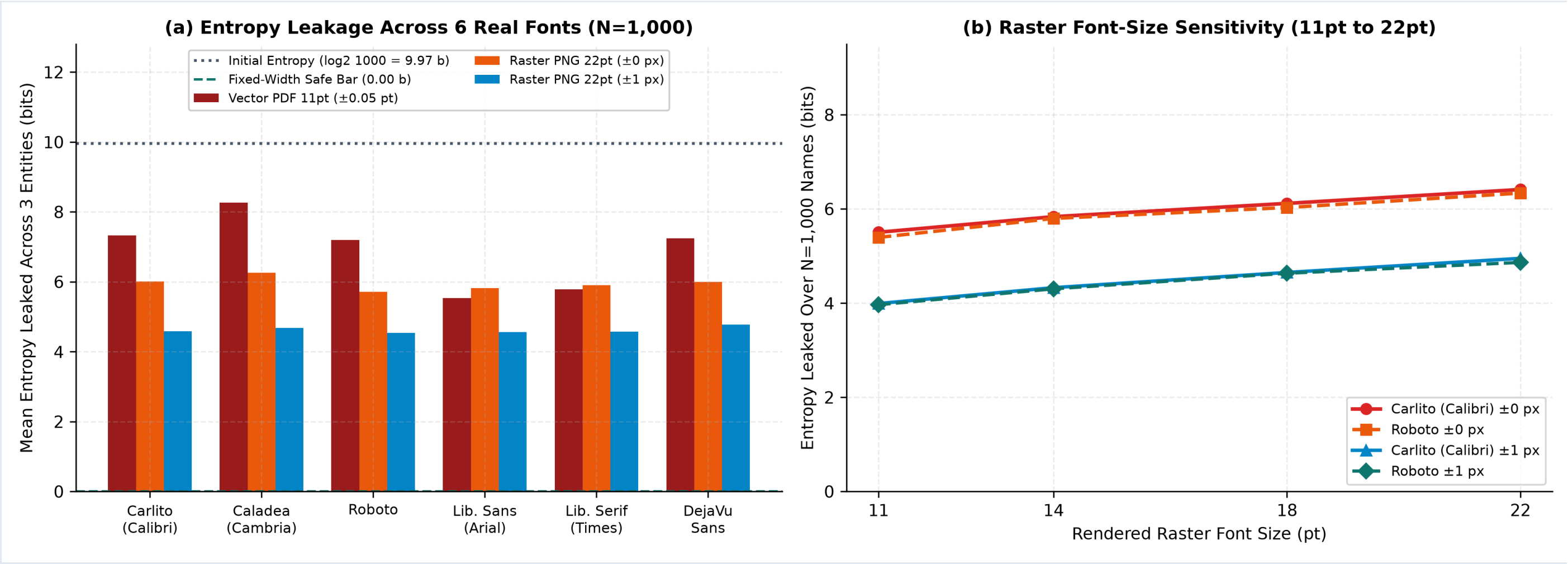

**Fig. 8.** (a) Mean leaked entropy across 3 entity corpora for 6 system fonts comparing vector PDF 11 pt vs. raster PNG 22 pt against fixed-width safe bars; (b) Monotonic raster leakage sensitivity across 11–22 pt on Carlito and Roboto.

## 9. Evolution: The 5-Rule Safe-Redaction Standard

Fixing visual redaction requires replacing perceptual assumptions with structural guarantees enforced before files leave a workstation:

- **R1: Excise, Never Filter.** Replace sensitive pixels with uniform opaque color or fresh CSPRNG noise over padded bounds; ban blur, pixelation, linear-light mosaics, IIR filters, and geometric warps.
- **R2: Enforce 100% Alpha & Fixed-Width Bars.** Eliminate translucent brushes across sRGB and linear-RGB stacks; mask proportional text using constant full-line bars independent of secret length or glyph metrics.
- **R3: Strip PDF Text, Image XObjects & History.** Physically remove vector spans, overlapping embedded images (`PDF_REDACT_IMAGE_PIXELS`),

XMP/Info metadata, and incremental history rather than drawing boxes, PencilKit stamps, or incremental ink annotations.

- **R4: Fresh-Buffer Container Re-encoding.** Serialize cropped or redacted PNG, JPEG, and WebP artifacts into clean buffers, stripping `oFFs`/`caNv` virtual-canvas geometry, EXIF/XMP chunks, and all post-EOF bytes.
- **R5: Automated Pre-Publication Gate.** Gate exports through our expanded `redaction_audit.py` CLI covering PNG `IEND`/`oFFs`/`caNv`, JPEG `EOI`/EXIF, WebP RIFF trailers/XMP, residual linear-light dark-box contrast (`Δ ≤ 80`), compression-aware mosaic periodicity, PDF vector and `/AP` appearance-stream annotation overlays, incremental revisions, embedded XObjects, and unstripped metadata.

## 10. Related Work, Threats to Validity & Scope

Prior work established statistical HMM attacks on blurred and mosaiced text (Hill et al. [6]), known-font linear matching for pixelation (Mellema's *Depix* [7]), PDF glyph-positioning leakage (Bland et al. [8]), and PNG truncation recovery (Aarons & Buchanan [9]). Our study bridges synthetic PoCs and real deployment conditions by evaluating live desktop imaging/PDF pipelines, pinned OSS source codebases, 15 end-to-end captures from proprietary OS editors and live chat services, lossy codecs, and multi-font vector PDFs.

**Threats to Validity & Reproducibility:** Two scope boundaries apply by design. First, known-font deconvolution and Depix assume candidate character set and font priors, and lossless vs. lossy compression thresholds depend on stroke width. Second, our proprietary capture matrix reflects current versions of Windows, Android, iOS, Discord, and WhatsApp (Standard); because closed apps update codecs and markup stacks silently, we keep the open `device_captures/` calibration suite and probe generator available so reviewers or teams can re-audit new releases or additional apps (such as macOS Preview, Slack, or Telegram) under identical rules. All scripts, corpora, captures, and benchmark artifacts ship inside Track 01 of `github.com/nighthawkk/nothing-is-safe`. Every measurement uses strictly synthetic data (dummy tokens and RFC 2606 `.example` identifiers).

## 11. Conclusion

Visual illegibility fails across real-world imaging editors, mobile and desktop markup apps, open-source annotators, live chat pipelines, and proportional fonts alike. By pairing deterministic attacks with empirical verification of live tools and releasing an expanded pre-publication auditor covering even appearance-stream PDF overlays, teams can replace fragile perceptual heuristics with verifiable structural redaction.